\documentclass[twocolumn]{aastex702}
\usepackage{CJK} 

\usepackage{url}

\usepackage{amsmath}
\usepackage{float}
\usepackage{rotating}
\usepackage{multirow}

\usepackage{fontawesome}
\usepackage{hyperref}
\usepackage{xcolor}

\definecolor{linkcolor}{rgb}{0.1216,0.4667,0.7059}

\newcommand{\codehref}[2]{%
  \href{#1}{#2\,{\color{linkcolor}\faFileCodeO}}%
}

\newcommand{\sini}{\ensuremath{\sin{i}}}

\newcommand{\kepler}{{\it Kepler}}
\newcommand{\ktwo}{{\it K2}}
\newcommand{\tess}{{\it TESS}}
\newcommand{\gaia}{{\it Gaia}}

\usepackage{gensymb}
\graphicspath{{./}{Figures/}}

\begin{document}

\begin{CJK*}{UTF8}{gbsn}

\title{Stellar Obliquities from Giant Planets to Stellar Companions in the Gaia DR4 Gold Sample}

\author[0000-0002-0376-6365]{Xian-Yu Wang}
\affiliation{Department of Astronomy, Indiana University, 727 East 3rd Street, Bloomington, IN 47405-7105, USA}
\email{xwa5@iu.edu}

\correspondingauthor{Xian-Yu Wang}
\email{xwa5@iu.edu}

\begin{abstract}
Stellar obliquity encodes information about companion formation and dynamical evolution, but measurements remain scarce at orbital separations of 1--3\,au. We address this gap statistically by combining {\it Gaia} DR4 astrometric orbits from the gold sample of dark companions below $120\,M_{\rm J}$ with rotational modulation from the {\it TESS} All-Sky Rotation Survey. If spins and orbits are aligned, hosts with edge-on orbits should exhibit larger modulation amplitudes than hosts with face-on orbits. The companions, predominantly orbiting K dwarfs, are divided into giant planets (companion-to-host mass ratio, $q<0.0276$), brown dwarfs ($0.0276\leq q<0.1$), and stellar companions ($q\geq0.1$). The modulation amplitude increases with orbital inclination at $3.1\sigma$ for giant planets and $2.8\sigma$ for brown dwarfs, reaching $4.4\sigma$ for the combined population, for which forward modeling yields an obliquity dispersion of $15^{+7}_{-8}\,^\circ$. Stellar companions show no detectable inclination dependence, with a lower amplitude slope than their substellar counterparts ($2.3\sigma$) and a larger inferred obliquity dispersion of $57^{+39}_{-20}\,^\circ$. A complementary analysis of \gaia\ epoch photometry shows a similar contrast between giant-planet and stellar-companion hosts. The low stellar obliquities of cold Jupiters and brown dwarfs are consistent with formation in circumstellar disks, whereas low-mass stellar companions may include a misaligned component, possibly originating from turbulent fragmentation of the cloud core.
\end{abstract}

\keywords{
\uat{Binary stars}{154} ---
\uat{Brown dwarfs}{185} ---
\uat{Extrasolar gas giants}{509}\\
\uat{\hspace{.13cm}Planetary alignment}{1243} ---
\uat{Stellar rotation}{1629} ---
\uat{Gaia}{2360}
}

\section{Introduction}
\label{sec:introduction}

Stellar obliquity, the angle between the spin axis of a star and the orbital angular-momentum vector of its companion, encodes information about the companion's formation and subsequent dynamical evolution \citep[e.g.,][]{Hale1994,WinnFabrycky2015,Albrecht2022}. A star and its disk draw their angular momentum from the same collapsing core, so giant planets that grow in the disk \citep{Pollack1996} and evolve quiescently should orbit close to the stellar equator, as the planets of the Solar System do \citep{Souami2012}. Yet a disk can be tilted relative to its star by chaotic accretion, by a stellar companion, or by magnetic torques \citep[e.g.,][]{Bate2010,Batygin2012,Lai2011}, so alignment at formation is an expectation to be tested.

Companions more massive than planets need not form in the disk. They may form by fragmentation of a massive disk, in the plane of that disk, or like binary stars by turbulent fragmentation of the collapsing cloud core \citep{Offner2010,Offner2023}, in which case their orbits need not share that plane at first \citep{Offner2016,Bate2018}. If disks are mostly aligned with their stars and cloud-core fragmentation contributes increasingly toward higher mass ratios, the stellar obliquity distribution may broaden with increasing companion-to-host mass ratio.

Most direct stellar obliquity measurements are concentrated among close-in planets, hot Jupiters in particular, because they rely primarily on the in-transit Rossiter--McLaughlin effect \citep[RM,][]{Rossiter1924,McLaughlin1924}. In these systems, tidal interactions may have altered the primordial spin--orbit configurations \citep[e.g.,][]{Winn2010,Albrecht2012,Lai2012,Zanazzi2025}, complicating the interpretation of their observed stellar obliquities. Warm Jupiters in single-star systems, for which tidal interactions are weaker, tend to be aligned \citep{Rice2022WJs_Aligned,Wang2024SixWJ,Espinoza2025}, suggesting that their alignment is primordial. At separations of a few au, where tidal realignment is negligible, stellar obliquity measurements remain sparse.

Recent observations have begun to reveal the spin--orbit architectures of disks and distant companions. Most young, isolated Sun-like stars are aligned with the outer regions of their protoplanetary disks, but about one third are not \citep{Biddle2025}. Among directly imaged companions at tens of au, giant planets appear more likely to be aligned than brown dwarfs \citep{Bowler2023}. Among cold Jupiters and brown dwarfs beyond 1\,au, misalignment increases with orbital eccentricity \citep{Biddle2026}, as it does among F-type binaries at 0.3--2.7\,au \citep{Marcussen2024}. Solar-type visual binaries, mostly F and G primaries with companions above about half their mass, appear more aligned at separations below about 30\,au \citep[][reanalyzing the sample of \citealt{Justesen2020}]{Poon2026}. These samples differ in host star and separation. How spin--orbit alignment varies from planetary to stellar companions on similar orbits around similar stars remains unknown.

\gaia\ Data Release 4 \citep[DR4;][]{GaiaCollaboration2026DR4} offers an opportunity to address this question with its gold sample of 1800 candidate dark companions with measured orbital inclinations, masses below $120\,M_{\rm J}$, and separations of 1--3\,au, predominantly around K dwarfs \citep{GaiaCollaboration2026BrownDwarfDesert,Sahlmann2026DR4Astrometricorbit}. If spins and orbits are aligned, hosts with edge-on orbits are seen equator-on and should show larger rotational modulation than hosts with face-on orbits \citep{Mazeh2015,MasudaDong2026}, which the \tess\ All-Sky Rotation Survey \citep[TARS;][]{Boyle2026TARS} measures.

\begin{figure*}
\centering
\includegraphics[width=\textwidth]{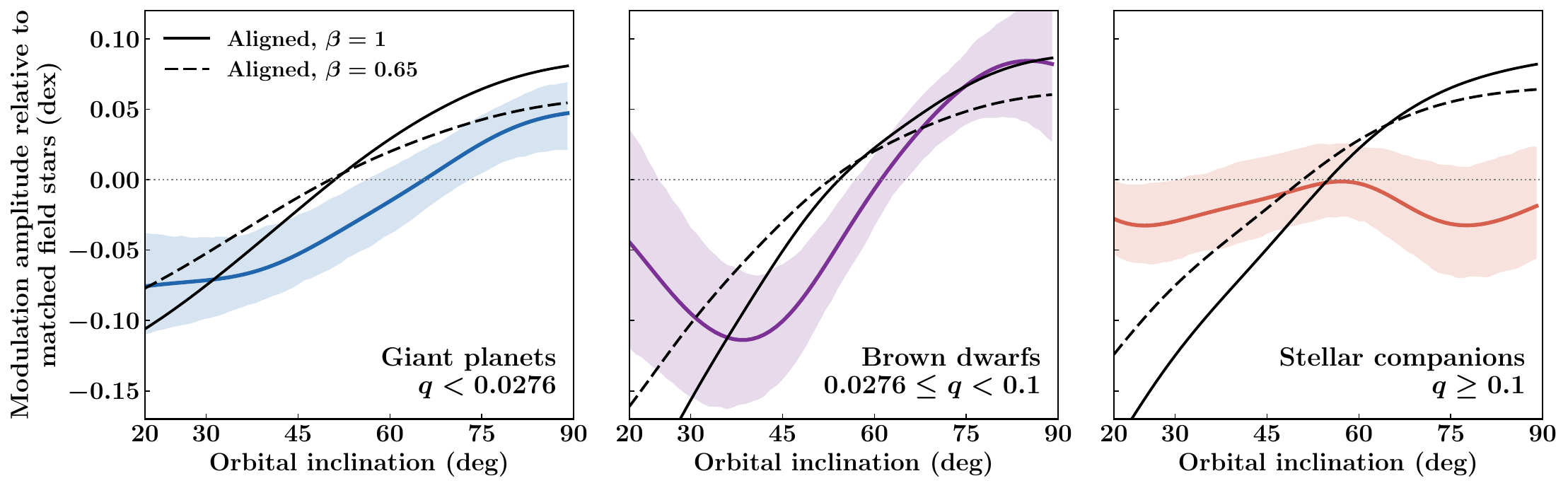}
\caption{Modulation amplitude of the hosts relative to matched field stars against the orbital inclination of their companions, for giant planets (left), brown dwarfs (middle), and stellar companions (right). Colored curves and bands show trends smoothed with a $10^\circ$ Gaussian kernel, broadened by the inclination uncertainty of each host, and their 68\% bootstrap confidence intervals. Black curves show the trends expected for perfectly aligned spins with amplitude exponents $\beta=1$ (solid) and $\beta=0.65$ (dashed).}
\label{fig:amplitude}
\end{figure*}

In this Letter, we use rotational modulation to compare the spin--orbit architectures of cold Jupiters, brown dwarfs, and low-mass stellar companions in the \gaia\ DR4 gold sample.\footnote{The code and data are available at GitHub\codehref{https://github.com/wangxianyu7/GaiaDR4GoldSampleStellarObliquity}{}.} Giant-planet and brown-dwarf hosts show an inclination-dependent modulation amplitude at $4.4\sigma$, supporting preferential spin--orbit alignment at separations where tidal realignment is negligible (Figure~\ref{fig:amplitude}). Stellar-companion hosts show a weaker dependence, with a slope lower than that below $q=0.1$ at $2.3\sigma$. The results are consistent with formation of the substellar companions in circumstellar disks and suggest a possible misaligned component among stellar companions.

\section{Sample and Data}
\label{sec:DataandSample}

\subsection{The Gaia DR4 Gold Sample}
\label{sec:DR4astrometriccompanions}

\gaia\ DR4 provides high-quality astrometric orbital solutions for a large population of long-period giant planets and other substellar companions. From these, \citet{GaiaCollaboration2026BrownDwarfDesert} constructed a ``gold sample'' of 1800 candidate dark companions with inferred masses below $120\,M_{\rm J}$, predominantly orbiting K dwarfs at separations of 1--3\,au. DR4 flags these sources in its validation table of dark-companion solutions \citep{Sahlmann2026DR4Astrometricorbit}. The sample requires a high-quality orbital solution with a period of 300--3000\,d, a reliable spectroscopic metallicity measurement for the host, a distance below 200\,pc, and a relative parallax uncertainty below 10\%. To limit contamination by luminous companions, a mixture model of the color--magnitude diagram gives the probability that the companion is dark ($P_{\rm dark}$) and the contamination fraction from bright companions ($C_{\rm bright}$), and the sample requires $P_{\rm dark}\geq0.9$ and $C_{\rm bright}<0.1$. For the 332 hosts (98 brown dwarfs and 234 stellar companions) that also have DR4 radial-velocity orbits, the spectroscopic periods agree with the astrometric ones to within 10\% for all but two, and the semi-amplitudes have a median ratio of 1.0 to those predicted from the astrometric orbits and masses.

We use these 1800 companions as flagged and divide them at two values of the companion-to-host mass ratio $q$. The first, $q=0.0276$, is the transition in host metallicity that \citet{GaiaCollaboration2026BrownDwarfDesert} locate within the brown-dwarf desert of this sample, at a companion mass of $23.1\pm1.2\,M_{\rm J}$ in their analysis, or $21^{+4}_{-3}\,M_{\rm J}$ for our hosts. The second, $q=0.1$, is roughly the largest disk-to-star mass ratio expected for a gravitationally stable circumstellar disk \citep{Adams1989,KratterLodato2016}, which \citet{Meyer2025} adopt as the upper limit for companions formed like planets, and corresponds to a companion mass of $75^{+13}_{-10}\,M_{\rm J}$ for our hosts. We refer to the companions below the first boundary as giant planets, which at these separations are cold Jupiters, to those between the two boundaries as brown dwarfs, and to those above the second as stellar companions.

Figure~\ref{fig:sample} compares the stellar and orbital properties of the three populations in our amplitude analysis. The giant-planet and brown-dwarf samples have broadly similar properties, except for their orbital inclination uncertainties (median values of $6.5^\circ$ and $1.4^\circ$, respectively), owing to their different astrometric signal strengths. The hosts of stellar companions are about 300\,K cooler and 0.6\,mag fainter, and their companions have slightly smaller semimajor axes. We account for differences in stellar properties in our amplitude analysis.

\subsection{TESS Rotational Modulation}
\label{sec:TESSrotationalmodulation}

We use rotation periods and modulation amplitudes from TARS \citep{Boyle2026TARS}, which searched the {\it TESS} full-frame images for periodic variability in 7.5 million stars with $T<16$ within 500\,pc. Through comparisons with rotation periods from \kepler, \ktwo, the Zwicky Transient Facility \citep{McQuillan2014,Reinhold2020K2Rot,Lu2022ZTFRot}, and open clusters, \citet{Boyle2026TARS} estimated that 93\% of the cataloged periods trace stellar rotation. We assess the effect of erroneous periods in Appendix~\ref{app:periods}.

We cross-match TARS with the \gaia\ DR4 gold sample using the \texttt{gaiadr4.dr3\_neighbourhood} table, finding that 1753 of the 1800 hosts were searched by TARS, spanning mass ratios of $q=0.0014$--0.22. We exclude 231 hosts in resolved wide binaries identified by \citet{ElBadry2021}, with chance-alignment probabilities below 0.1 and a median projected separation of about 770\,au, because stellar companions can alter spin--orbit configurations through subsequent dynamical interactions \citep[e.g.,][]{Wu2003,FabryckyTremaine2007,Naoz2016}. The remaining sample comprises 520 giant-planet, 442 brown-dwarf, and 560 stellar-companion hosts, with similar orbital period and eccentricity distributions.

We retain hosts with detected rotation periods of at least 1\,d, excluding those with periods shorter than 5\,d that TARS flags as possibly contaminated by nearby sources, as well as those with \tess\ contamination ratios exceeding unity. Our final sample consists of 148 giant-planet, 64 brown-dwarf, and 89 stellar-companion hosts.

\section{Method}
\label{sec:Methodology}

If the stellar spin is aligned with the orbital angular momentum of its companion, a host with an edge-on orbit is seen equator-on, and its spots rotate in and out of view. A host with a face-on orbit is seen close to pole-on and exhibits weak modulation. The modulation amplitude should then increase with the orbital \sini, whereas for an isotropic distribution of stellar spins, no such dependence is expected. The same reasoning has been applied to the hosts of transiting planets, whose rotational modulation amplitudes should be larger than those of comparable field stars if their spins are aligned \citep{Mazeh2015,MasudaDong2026}.

\begin{figure*}
\centering
\includegraphics[width=0.78\textwidth, trim=0 10 0 0, clip]{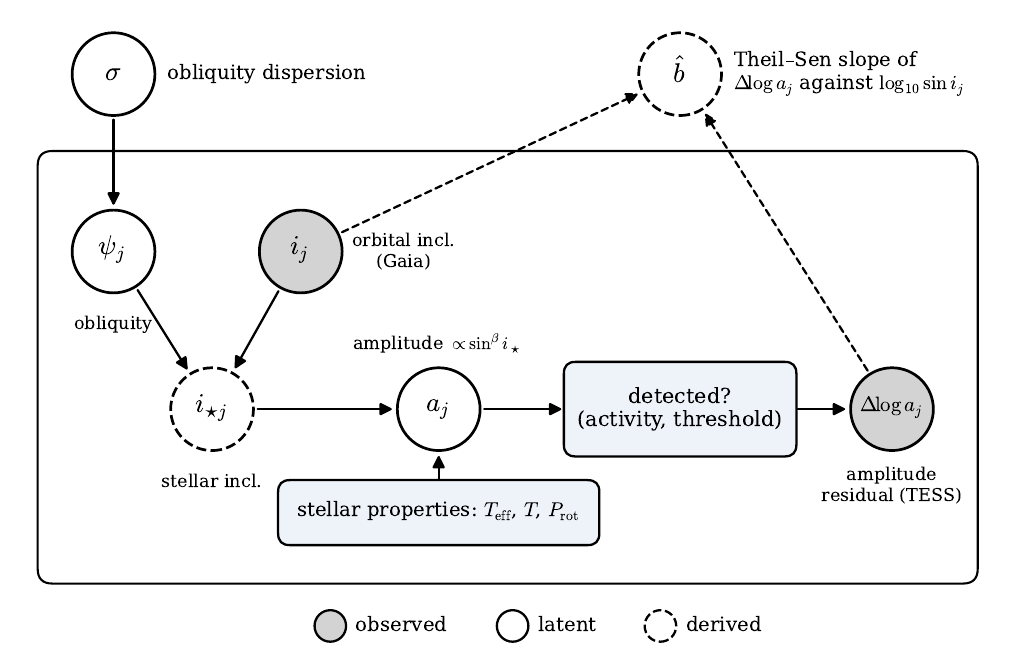}
\caption{Forward model used to translate amplitude slopes into obliquity dispersions. The rounded box encloses the quantities of each host $j$. For each host, the obliquity $\psi_j$ is drawn from a Fisher distribution of width $\sigma$ and, together with the orbital inclination $i_j$, sets the stellar inclination $i_{\star j}$ and hence the modulation amplitude $a_j$, which also depends on the effective temperature $T_{\rm eff}$, \tess\ magnitude $T$, and rotation period $P_{\rm rot}$ of the host. Only hosts that are active and exceed the \tess\ detection threshold enter the measured sample. The Theil--Sen slope $\hat b$ of the measured amplitudes against $\log_{10}\sin i$ is compared with the same statistic of simulated samples to constrain $\sigma$.}
\label{fig:model}
\end{figure*}

\subsection{Amplitude Residuals}
\label{sec:amplitude}

Because rotational modulation amplitudes depend on stellar properties and photometric sensitivity, we compare each host with 64 TARS field stars of similar effective temperature, rotation period, and {\it TESS} magnitude, following \citet{MasudaDong2026}. We define the amplitude residual as the logarithmic modulation amplitude of the host minus the median logarithmic amplitude of its matched field stars. We restrict the reference stars to those with a single reported rotation period and a renormalized unit weight error \citep[RUWE,][]{Lindegren2018,Lindegren2021} below 1.25. We consider only stars with detected rotational modulation, for which the modulation amplitudes and rotation periods required for matching are available, and account for this selection in the forward model.

We quantify the inclination dependence of the amplitude residual using its slope with respect to $\log_{10}\sin i$, estimated with the Theil--Sen estimator \citep{Theil1950,Sen1968}, which is robust to outliers. If the modulation amplitude scales as $\sin^\beta i_\star$, the slope is expected to be $\beta$ for perfectly aligned systems and zero for isotropically oriented stellar spins, in the absence of observational biases and measurement uncertainties.

\subsection{Statistical Significance}
\label{sec:significance}

We assess the statistical significance of the observed slopes using permutation tests, randomly shuffling the orbital inclinations among hosts within bins of astrometric orbit significance, defined as the ratio of the astrometric semimajor axis to its uncertainty. We use $10^6$ permutations for every test and express the resulting probabilities as equivalent one-sided Gaussian significances. Unless otherwise stated, the quoted slope uncertainties are the standard deviations of the corresponding permutation null distributions, rather than sampling uncertainties of the slope estimators.

As a control experiment, we repeat the analysis using eight field stars per host, matched in sky position, effective temperature, {\it TESS} magnitude, and distance, assigning them the orbital inclination of the corresponding host. These control samples show no comparable inclination dependence. Restricting the control samples to stars with detected rotation and additionally matching in rotation period yields a slope of $-0.02\pm0.06$ for giant planets and brown dwarfs combined. Table~\ref{tab:bias} lists further controls built from all TARS rotators matched in the same way as the reference. Their slopes lie within 0.08 of zero, except when the matched rotators are restricted to within $5^\circ$ of each host, which gives $-0.13\pm0.07$ below $q=0.1$. An offset of this sign would lower rather than raise the observed slopes. Further details are provided in Appendix~\ref{app:permutation}.

\begin{deluxetable*}{lcrrcccc}
\tablecaption{Amplitude slopes and obliquity dispersions \label{tab:results}}
\tabletypesize{\footnotesize}
\tablehead{
\colhead{Sample} & \colhead{Mass ratio} & \colhead{$N$} & \colhead{$N_{\rm amp}$} & \colhead{Amplitude slope} & \colhead{Significance} & \colhead{$\sigma$ ($\beta=1$)} & \colhead{$\sigma$ ($\beta=0.65$)} \\
\colhead{} & \colhead{} & \colhead{} & \colhead{} & \colhead{} & \colhead{} & \colhead{(deg)} & \colhead{(deg)}
}
\startdata
Giant planets & $q<0.0276$ & 520 & 148 & $0.70\pm0.22$ & $3.1\sigma$ & $14^{+11}_{-9}$ & $11^{+11}_{-8}$ \\
Brown dwarfs & $0.0276\leq q<0.1$ & 442 & 64 & $0.59\pm0.20$ & $2.8\sigma$ & $18\pm10$ & $11^{+11}_{-8}$ \\
Giant planets and brown dwarfs & $q<0.1$ & 962 & 212 & $0.66\pm0.15$ & $4.4\sigma$ & $15^{+7}_{-8}$ & $8^{+8}_{-6}$ \\
Stellar companions & $q\geq0.1$ & 560 & 89 & $0.06\pm0.17$ & $-0.2\sigma$ & $57^{+39}_{-20}$ & $52^{+40}_{-21}$ \\
\enddata
\tablecomments{$N$ and $N_{\rm amp}$ are the numbers of searched hosts and of hosts in the amplitude test. Slope uncertainties are the standard deviations of the permutation null distributions, and significances are derived from the permutation $p$-values. Dispersions are posterior medians with 68\% credible intervals.}
\end{deluxetable*}

\subsection{From Slopes to Obliquity Dispersions}
\label{sec:orientationmodel}
We translate the observed amplitude slopes into constraints on stellar obliquities through forward modeling (Figure~\ref{fig:model}). We assume that the stellar obliquity $\psi$ follows a Fisher distribution about the orbital angular momentum vector,
\begin{equation}
 p(\psi)\propto e^{\kappa\cos\psi}\sin\psi,
\end{equation}
where $\kappa$ is the concentration parameter and $\sigma\equiv\kappa^{-1/2}$, in radians and quoted in degrees, characterizes the angular dispersion. For small $\sigma$, $\psi$ follows a Rayleigh distribution with scale $\sigma$. The stellar inclination is then given by
\begin{equation}
 \cos i_\star=\cos\psi\cos i+\sin\psi\sin i\cos\phi,
\end{equation}
where the true orbital inclination $i$ is drawn from the distribution of the \gaia\ measurement, and $\phi$ is an azimuth drawn uniformly between 0 and $2\pi$. Photometric modulation cannot distinguish between aligned and anti-aligned configurations, so our obliquity constraints are conditional on the adopted Fisher distribution. 

We simulate the observed sample with a model of stellar activity and detection. The logarithmic modulation amplitude of an active host depends on its effective temperature, \tess\ magnitude, and rotation period, and on the stellar inclination as $\beta\log_{10}\sin i_\star$. The probability that a host is active depends on its tangential velocity, a proxy for stellar age, and an active host is detected when its amplitude exceeds a magnitude-dependent threshold. We fit this model to the detections, amplitudes, and rotation periods of each companion group (Appendix~\ref{app:simulation}).

For each dispersion on a grid, we generate 5000 realizations of the observed sample for both $\beta=1$ (spots confined to low latitudes) and $\beta=0.65$, which reproduces the 15\%--16\% lower rotational variability of randomly inclined Sun-like stars in the \kepler\ and \tess\ passbands \citep{Nemec2020}. We measure the amplitude slopes in the same way as for the observations and combine the likelihood of the observed slope with the prior $p(\kappa)\propto(1+\kappa^2)^{-3/4}$ of \citet{Fabrycky2009} to infer the posterior median and 68\% credible interval of $\sigma$. 

\begin{figure*}
\centering
\includegraphics[width=\textwidth]{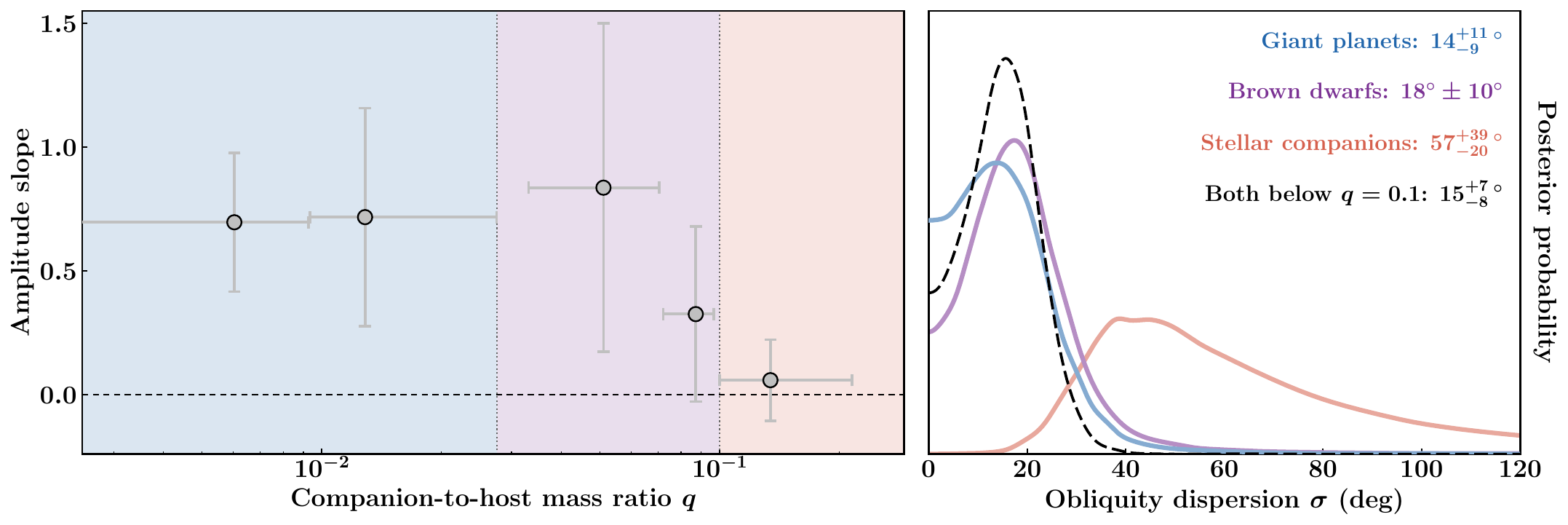}
\caption{Amplitude slope against mass ratio, and the obliquity dispersion it implies. In the left panel each group is divided into bins with equal numbers of hosts, two for the giant planets and for the brown dwarfs, and one for the stellar companions. Points mark the median $q$ of each bin, horizontal bars its range in $q$, and vertical bars the standard deviation of 300 bootstrap resamples. The shaded regions mark the giant planets ($q<0.0276$, blue), the brown dwarfs ($0.0276\leq q<0.1$, purple), and the stellar companions ($q\geq0.1$, red), and the dashed line a slope of zero, the expectation for isotropic spins. The right panel shows the posterior probability of the obliquity dispersion of the three groups in the same colors, for $\beta=1$ and the prior of \citet{Fabrycky2009}, with the posterior medians and 68\% credible intervals.}
\label{fig:massratio}
\end{figure*}

\section{Low Obliquities below a Mass Ratio of 0.1}
\label{sec:Results}

\subsection{Hosts of Giant Planets and Brown Dwarfs Vary More at High Orbital Inclination}
\label{sec:robustness}

For giant planets and brown dwarfs, hosts with face-on orbits vary less than matched field stars, whereas hosts with edge-on orbits vary more, as expected for aligned spins. The amplitude slopes are $0.70\pm0.22$ ($3.1\sigma$) for giant planets and $0.59\pm0.20$ ($2.8\sigma$) for brown dwarfs, reaching $0.66\pm0.15$ ($4.4\sigma$) for the combined population (Table~\ref{tab:results}). For comparison, perfectly aligned giant-planet systems would yield slopes of 0.87 and 0.61 for $\beta=1$ and 0.65, respectively.

The inclination dependence persists when stellar properties are adjusted within the host sample rather than through matched field stars, with significances of $4.1$--$4.5\sigma$ for giant planets and brown dwarfs combined. Across the alternative analysis methods in Table~\ref{tab:bias}, the significance ranges from $3.0\sigma$ to $4.6\sigma$. The signal also persists after removing hosts with low orbital inclinations or poorly constrained inclinations (Appendix~\ref{app:periods}).

The detection of rotation is itself associated with orbital inclination. Among the 495 searched giant-planet hosts that pass the TESS contamination cut and have no detected period below 1\,d, periods are detected in 36\% of hosts above $60^\circ$ and 23\% below it, compared with 31\% and 29\% predicted for aligned spins, and the detected hosts have a higher mean $\log_{10}\sin i$ than the undetected hosts at $3.2\sigma$. This mismatch limits the conversion of the observed amplitude trend into an obliquity dispersion, which we examine below and in Appendix~\ref{app:dispersion}.

\subsection{\texorpdfstring{An Obliquity Dispersion of About $15^\circ$}{An Obliquity Dispersion of About 15 deg}}
\label{sec:dispersion}

Assuming $\beta=1$, forward modeling yields obliquity dispersions of $14^{+11}_{-9}\,^\circ$ for giant planets and $18\pm10\,^\circ$ for brown dwarfs (Table~\ref{tab:results} and the right panel of Figure~\ref{fig:massratio}). For the combined population, the dispersion is $15^{+7}_{-8}\,^\circ$, with a 95\% upper limit of $27^\circ$.

The inferred dispersion depends on both the amplitude response to stellar inclination and the detection model. For the combined population, $\beta=0.65$ gives $8^{+8}_{-6}\,^\circ$ with a 95\% upper limit of $22^\circ$, while marginalizing over $\beta=0.3$--1.2 gives an upper limit of $26^\circ$. A model adjusted to approximate the observed inclination dependence of rotation detection instead gives an upper limit of $30^\circ$ for $\beta=1$. Across these models, the 95\% upper limit ranges from $22^\circ$ to $30^\circ$ (Figure~\ref{fig:dispersion}). Dispersions below about $10^\circ$ cannot be distinguished from perfect alignment.

\subsection{A Lower Amplitude Slope for Stellar Companions}
\label{sec:stellar}

The stellar companions show no detectable inclination dependence of the modulation amplitude (right panel of Figure~\ref{fig:amplitude}), with a slope of $0.06\pm0.17$. For aligned spins, forward modeling of these hosts predicts slopes of 0.86 and 0.55 for $\beta=1$ and 0.65, respectively. The amplitude slope below $q=0.1$ exceeds that of the stellar companions by $0.60\pm0.28$ ($2.3\sigma$, one-sided permutation test). To construct the null distribution of this contrast, we randomly permute the group labels of the pooled hosts and recompute the difference in amplitude slopes. When hosts are resampled within each group, the difference is positive in 99.3\% of the resamples, while permuting the labels within bins of effective temperature, \tess\ magnitude, and rotation period gives a significance of $2.1\sigma$. The interpretation of this contrast in terms of stellar obliquities assumes that rotational modulation has a similar dependence on stellar inclination across the companion populations. The similar Rossby numbers of their hosts \citep[0.49--0.50,][]{CranmerSaar2011} suggest comparable magnetic activity regimes.

The contrast remains positive across the tests in Table~\ref{tab:bias}, but its significance ranges from $0.5\sigma$ to $2.7\sigma$. It is particularly weak among hosts rotating more slowly than about 15\,d, for which the slope below $q=0.1$ also decreases. Brown dwarfs and stellar companions provide a closer comparison in orbital properties and inclination precision, yet their slopes differ by $0.53\pm0.28$. 

All giant-planet and brown-dwarf bins yield positive slopes, whereas stellar companions show no detectable trend (left panel of Figure~\ref{fig:massratio}). For $\beta=1$, the inferred obliquity dispersion of stellar companions is $57^{+39}_{-20}\,^\circ$ (Table~\ref{tab:results}). This dispersion is poorly constrained and sensitive to the adopted prior, since the amplitude slope becomes insensitive to dispersions above about $60^\circ$. The results therefore suggest a broader obliquity distribution for stellar companions than for giant planets and brown dwarfs, without tightly constraining its width.

\gaia\ DR4 epoch photometry provides an independent measurement of the variability of hosts drawn from the same gold sample (Appendix~\ref{app:gaia}). Among the more chromospherically active hosts, the slope is $0.81\pm0.18$ for giant planets and $-0.03\pm0.11$ for stellar companions. The \gaia\ photometry thus supports the contrast between giant planets and stellar companions, although the brown-dwarf results are more sensitive to the activity selection.

\section{Discussion}
\label{sec:Discussion}

\subsection{Comparison with Previous Measurements}
\label{sec:comparison}


Giant-planet hosts with orbital inclinations above $70^\circ$ exhibit modulation amplitudes about 0.06\,dex larger than those of matched field stars, comparable to the excess of 0.07--0.09\,dex measured for \kepler\ planet hosts \citep{MasudaDong2026} and the 0.07\,dex expected between equator-on and randomly oriented Sun-like stars \citep{Nemec2020}.

Our results are consistent with individual stellar obliquity constraints for distant companions. Among 69 cold Jupiters and brown dwarfs with individual constraints, 28\% are misaligned \citep{Biddle2026}. Among directly imaged substellar companions, \citet{Bowler2023} found an emerging preference for spin--orbit alignment among giant planets, whereas brown dwarfs exhibit a mixture of aligned and misaligned configurations. Notably, seven of the eight companions in their sample within 20\,au are consistent with alignment. This population-level picture remains unchanged with the updated orbital constraints from GRAVITY interferometry \citep{Roberts2026}. Our results suggest that the preference for alignment at separations of a few au extends from giant planets into the brown-dwarf regime.

Recent measurements of mutual inclinations in systems hosting distant substellar companions also reveal relatively flat orbital architectures, with population dispersions of about $10^\circ$--$15^\circ$ for giant-planet pairs \citep{Handley2026,Lammers2026,kalinowski2026nearlycoplanarorbitsgiant} and about $15^\circ$ for cold Jupiters with inner transiting planets \citep{Xiao2026,Masuda2026,dai2026innerouterorbitalalignmentgaia,EspinozaRetamal2026}. These measurements constrain the alignment between orbits, whereas our results constrain the alignment between the stellar spin and the orbit. Together, these results suggest a high degree of angular-momentum coherence in systems hosting distant substellar companions.

For stellar companions, previous studies have explored spin--orbit alignment across a wide range of orbital separations. Low-mass eclipsing binaries with periods of a few days have obliquities of $8^\circ$--$29^\circ$ \citep{Spejcher2025,Gan2026VLM,Spejcher2026}, and solar-type visual binaries appear more aligned within about 30\,au \citep{Poon2026}. At separations comparable to ours, \citet{Marcussen2024} found weaker alignment at higher eccentricities among binaries with F-type primaries.

Spin--orbit alignment may also depend on the primary mass. Using projected rotation velocities, \citet{Smith2024} detected preferential alignment among binaries with B8--F1 primaries at 0.5--5\,au even in their lowest mass-ratio bin ($q<0.32$), with stronger alignment toward higher primary masses. Our sample extends this comparison to predominantly K-dwarf primaries with lower mass ratios ($q\approx0.1$--0.2). Although the two studies use different inclination tracers and mass-ratio ranges, the weak alignment signal in our sample suggests that this dependence on primary mass may extend to the K-dwarf regime.

\subsection{Implications for Companion Formation and Dynamical Evolution}
\label{sec:scenario}

The low obliquities of giant planets and brown dwarfs are consistent with their formation in circumstellar disks. If the disks of K dwarfs are mostly aligned with their stars, companions formed through either core accretion or disk fragmentation are expected to inherit this alignment \citep{Offner2023}, and our measurements do not distinguish between the two. Using the empirical prescription of \citet{Albrecht2012} for convective envelopes, the estimated tidal realignment times exceed $10^{16}$\,yr for every system considered here, so the observed alignment may preserve information about the formation of these companions.

This alignment does not require dynamically quiescent histories. The companions have a median eccentricity of 0.44, and the subsamples with eccentricities below and above 0.4 both show the alignment signal (Table~\ref{tab:bias}). Such eccentricities could arise from interactions with the gas disk without substantially tilting the orbits \citep{GoldreichSari2003,Papaloizou2001,Bitsch2013,Romanova2023}. A misaligned component could arise from the tilting of disks during formation \citep{Bate2010,Batygin2012,Lai2011}, as observed among young Sun-like stars \citep{Biddle2025,davies2019star}, or from later dynamical interactions \citep{Chatterjee2008,JuricTremaine2008,Schib2025}.

Toward higher mass ratios, an increasing fraction of companions may form like stellar binaries. Disk fragmentation becomes less likely toward lower stellar masses \citep{KratterLodato2016}, so for such hosts the inward migration of companions formed by turbulent fragmentation of the cloud core may become more important \citep{TokovininMoe2020}. This formation channel can produce initially uncorrelated spin and orbital angular momenta \citep{Offner2016,Lee2019}. Although subsequent accretion from a common reservoir promotes spin--orbit alignment \citep{Bate2012,Filippova2026}, continued accretion also tends to drive the mass ratio toward unity \citep{Kratter2010}. Companions that remain at low mass ratios ($q\approx0.1$--0.2) may therefore retain more of their initial spin--orbit misalignments, which could account for the weaker alignment signal of our stellar companions.

The two formation channels likely overlap in mass ratio \citep{Meyer2025}, and our data do not establish a transition at $q=0.1$. If cloud-core fragmentation contributes below this boundary, the small effective dispersion we infer could mask a misaligned component within a predominantly aligned population. Brown dwarfs and stellar companions in our sample have nearly identical median eccentricities (0.45 and 0.47), yet the alignment signal is stronger among brown dwarfs. If larger samples confirm this contrast, stellar obliquity may distinguish companion formation histories even among populations with similar eccentricity distributions.

\section{Summary}
\label{sec:summary}

We have investigated the spin--orbit architectures of giant planets, brown dwarfs, and low-mass stellar companions, predominantly around K dwarfs at separations of 1--3\,au. Combining \gaia\ DR4 astrometric orbits with \tess\ rotational modulation for 301 hosts, we find that the modulation amplitude increases toward edge-on orbits for both giant planets ($3.1\sigma$) and brown dwarfs ($2.8\sigma$). The combined population below $q=0.1$ exhibits this dependence at $4.4\sigma$, indicating preferential spin--orbit alignment. For $\beta=1$, the inferred obliquity dispersion is $15^{+7}_{-8}\,^\circ$, with 95\% upper limits ranging from $22^\circ$ to $30^\circ$ across the amplitude-response and detection models.

Hosts of stellar companions with $q\approx0.1$--0.2 show no detectable dependence of modulation amplitude on orbital inclination. Their amplitude slope is lower than that of the combined giant-planet and brown-dwarf population at $2.3\sigma$. \gaia\ epoch photometry shows a similar contrast between giant planets and stellar companions. For the same model, stellar companions favor a broader obliquity distribution, with a dispersion of $57^{+39}_{-20}\,^\circ$, although this dispersion is poorly constrained and sensitive to the adopted prior.

Taken together, our results suggest that the stellar obliquity distribution may broaden toward higher companion-to-host mass ratios. The preference for alignment extends from cold Jupiters through the brown-dwarf regime, while the weaker alignment signal for low-mass stellar companions may reflect an increasing contribution from cloud-core fragmentation. At separations where tides have done little to erase the imprint of formation, stellar obliquities offer a complementary probe of the transition from planetary to stellar companions.

\begin{acknowledgments}
We are grateful to Stella Offner, Michael Meyer, Songhu Wang, and Cristobal Petrovich for helpful discussions. This work has made use of data from the European Space Agency (ESA) mission Gaia (https://www.cosmos.esa.int/gaia), processed by the Gaia Data Processing and Analysis Consortium (DPAC, https://www.cosmos.esa.int/web/gaia/dpac/consortium). Funding for the DPAC has been provided by national institutions, in particular the institutions participating in the Gaia Multilateral Agreement. X.-Y. W. acknowledges support from the Sullivan Prize Fellowship.

ChatGPT-6.2 Sol and Claude Fable 5.2 were used for code development, literature review, proofreading, and editing. All AI-generated content was reviewed and edited by the author, who takes full responsibility for the content of this manuscript.

\end{acknowledgments}

\facilities{Gaia, TESS}\software{Astropy \citep{astropy2013,astropy2018,astropy2022}, astroquery \citep{astroquery}, JAX \citep{jax}, Matplotlib \citep{matplotlib}, NumPy \citep{numpy}, NumPyro \citep{numpyro2025}, pandas \citep{pandas}, SciPy \citep{scipy}}

\clearpage
\appendix
\onecolumngrid

\renewcommand{\thefigure}{\thesection\arabic{figure}}
\renewcommand{\thetable}{\thesection\arabic{table}}
\renewcommand{\theHfigure}{\thesection\arabic{figure}}
\renewcommand{\theHtable}{\thesection\arabic{table}}
\setcounter{figure}{0}
\setcounter{table}{0}

\section{Sample Properties}
\label{app:sample}
\setcounter{figure}{0}

\begin{figure*}
\centering
\includegraphics[width=\textwidth]{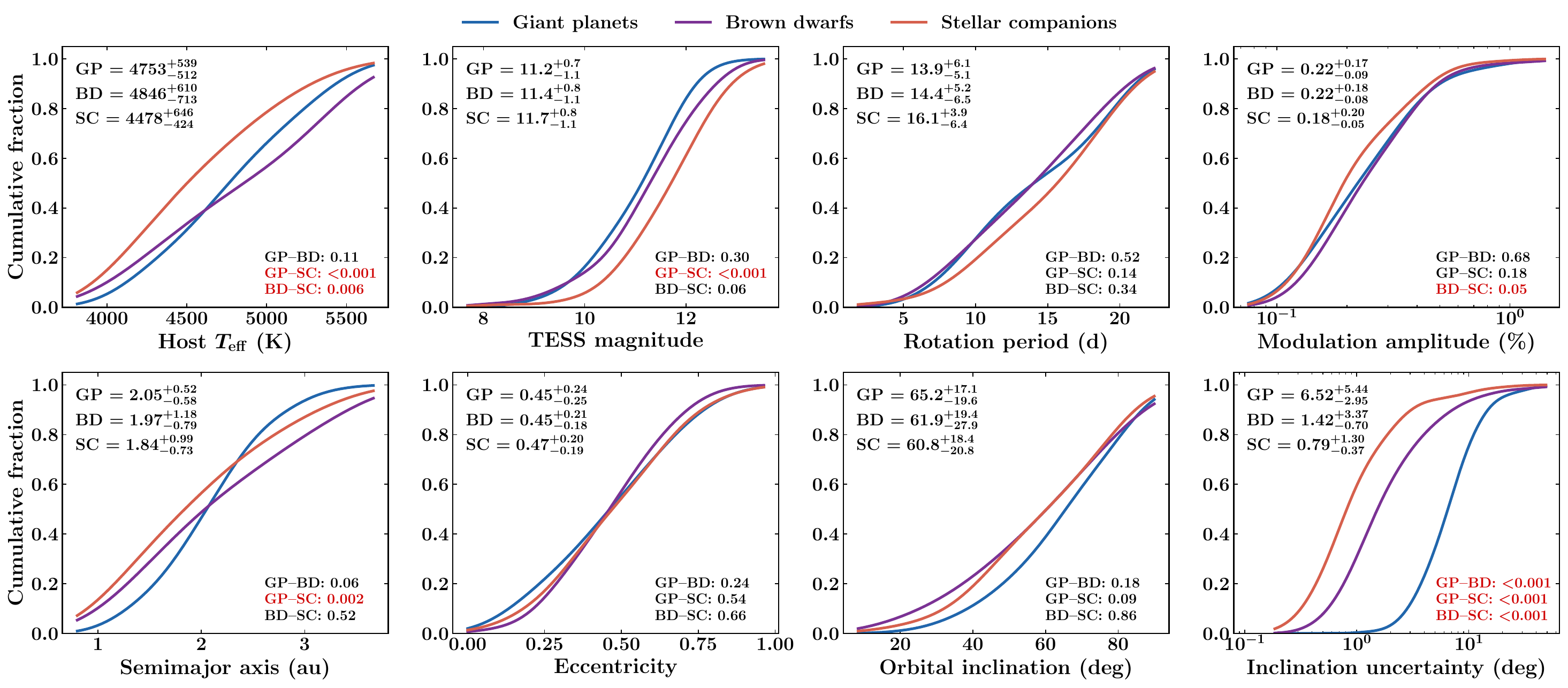}
\caption{Host and orbit properties of the giant planets (GP, 148 hosts), brown dwarfs (BD, 64), and stellar companions (SC, 89) in the amplitude test. The curves are cumulative distributions smoothed with a Gaussian kernel. Each panel lists the median and the central 68\% range of the three groups, and the $p$-values of two-sample Kolmogorov--Smirnov tests between them, in red where they are below 0.05. \label{fig:sample}}
\end{figure*}

Figure~\ref{fig:sample} compares the 301 hosts in the amplitude test. We use the 24 two-sample Kolmogorov--Smirnov tests as complementary comparisons. Without a correction for multiple testing, values near $p=0.05$ provide limited evidence for a difference, and larger values do not establish equivalence.

For giant-planet hosts, subtracting the matched field-star reference nearly doubles the amplitude slope, from 0.37 to 0.70. The raw slope can be suppressed because hosts on more nearly edge-on orbits tend to rotate more slowly (Spearman $\rho=+0.10$ for logarithmic rotation period), and slower rotators exhibit weaker modulation. Among the giant-planet hosts in the amplitude test, the orbital inclination also correlates with effective temperature ($\rho=-0.24$) and \tess\ magnitude ($\rho=+0.25$), more strongly than among all searched hosts ($\rho=-0.09$ and $+0.05$). Fewer than 3\% of simulated samples reach the observed correlations, which may reflect the inclination-dependent detection of rotational modulation described in Section~\ref{sec:robustness}. The alternative treatments in Table~\ref{tab:bias} assess the sensitivity of the slope to these correlations, while the amplitude-limited analysis in Appendix~\ref{app:dispersion} reduces the dependence of the inferred dispersions on the selection model.

\section{Robustness of the Results}
\label{app:robust}
\setcounter{figure}{0}

\begin{deluxetable}{clcccccc}
\tablecaption{Amplitude slopes and their contrasts under changes in the analysis method, the observations, and the host sample\label{tab:bias}}
\tabletypesize{\scriptsize\setlength{\tabcolsep}{2pt}}
\tablehead{\colhead{Case} & \colhead{Analysis} & \colhead{$N$ (GP/BD/SC)} & \colhead{GP} & \colhead{BD} & \colhead{$q<0.1$} & \colhead{SC} & \colhead{Contrast}}
\startdata
1 & Adopted analysis & 148/64/89 & $0.70\pm0.22$ ($3.1$) & $0.59\pm0.20$ ($2.8$) & $0.66\pm0.15$ ($4.4$) & $0.06\pm0.17$ ($-0.2$) & $0.60\pm0.28$ ($2.3$) \\
\cutinhead{Analysis method}
2 & Unstratified permutation & --- & $0.70\pm0.24$ ($2.9$) & $0.59\pm0.19$ ($3.0$) & $0.66\pm0.16$ ($4.0$) & $0.06\pm0.18$ ($0.4$) & $0.60\pm0.28$ ($2.3$) \\
3 & Permutation within bins of $T$ & --- & $0.70\pm0.24$ ($2.3$) & $0.59\pm0.19$ ($2.0$) & $0.66\pm0.15$ ($3.3$) & $0.06\pm0.17$ ($0.2$) & $0.60\pm0.28$ ($2.4$) \\
4 & Within-host adjustment, linear & --- & $0.56\pm0.18$ ($2.6$) & $0.55\pm0.18$ ($3.0$) & $0.62\pm0.14$ ($4.5$) & $0.12\pm0.16$ ($0.1$) & $0.50\pm0.27$ ($2.0$) \\
5 & Within-host adjustment, quadratic & --- & $0.43\pm0.17$ ($2.4$) & $0.41\pm0.15$ ($3.0$) & $0.51\pm0.13$ ($4.1$) & $0.14\pm0.15$ ($0.6$) & $0.37\pm0.24$ ($1.6$) \\
6 & Within-host linear, no significance bins & --- & $0.56\pm0.22$ ($2.5$) & $0.55\pm0.17$ ($3.2$) & $0.62\pm0.15$ ($4.3$) & $0.12\pm0.18$ ($0.7$) & $0.50\pm0.27$ ($2.0$) \\
7 & Raw amplitude, no reference & --- & $0.37\pm0.25$ ($1.4$) & $0.65\pm0.20$ ($2.9$) & $0.49\pm0.17$ ($3.3$) & $0.24\pm0.18$ ($0.6$) & $0.25\pm0.31$ ($0.8$) \\
8 & Least-squares slope & --- & $0.49\pm0.16$ ($3.1$) & $0.19\pm0.18$ ($1.2$) & $0.31\pm0.12$ ($3.0$) & $-0.04\pm0.17$ ($-0.6$) & $0.35\pm0.22$ ($1.8$) \\
9 & Residual period trend removed & --- & $0.63\pm0.22$ ($2.8$) & $0.64\pm0.20$ ($3.1$) & $0.64\pm0.15$ ($4.6$) & $0.10\pm0.17$ ($0.1$) & $0.53\pm0.29$ ($2.0$) \\
10 & Field-star reference within $5^\circ$ & --- & $0.63\pm0.20$ ($2.8$) & $0.68\pm0.18$ ($3.3$) & $0.64\pm0.14$ ($4.6$) & $0.09\pm0.17$ ($-0.1$) & $0.54\pm0.27$ ($2.1$) \\
\cutinhead{Observations}
11 & Stricter dark-companion cut & 137/58/82 & $0.65\pm0.22$ ($3.1$) & $0.70\pm0.19$ ($3.7$) & $0.67\pm0.15$ ($4.2$) & $0.09\pm0.17$ ($0.2$) & $0.58\pm0.29$ ($2.2$) \\
12 & Inclination uncertainty $<20^\circ$ & 142/63/88 & $0.88\pm0.27$ ($3.4$) & $0.67\pm0.21$ ($3.2$) & $0.78\pm0.16$ ($4.6$) & $0.06\pm0.17$ ($-0.1$) & $0.72\pm0.32$ ($2.6$) \\
13 & Inclination uncertainty $<10^\circ$ & 117/61/86 & $1.06\pm0.42$ ($2.5$) & $0.72\pm0.23$ ($2.9$) & $0.85\pm0.20$ ($4.5$) & $0.04\pm0.18$ ($-0.3$) & $0.82\pm0.35$ ($2.6$) \\
14 & Resolved wide binaries kept & 175/74/99 & $0.56\pm0.20$ ($3.0$) & $0.49\pm0.17$ ($2.5$) & $0.53\pm0.14$ ($4.0$) & $0.07\pm0.17$ ($0.1$) & $0.46\pm0.26$ ($1.9$) \\
15 & Hosts with $0.08\leq q<0.12$ removed & 148/41/59 & $0.70\pm0.22$ ($3.0$) & $0.89\pm0.31$ ($2.6$) & $0.75\pm0.19$ ($4.6$) & $0.04\pm0.24$ ($-0.2$) & $0.71\pm0.38$ ($2.1$) \\
16 & Contamination ratio $<0.1$ & 115/50/70 & $0.94\pm0.29$ ($3.0$) & $0.78\pm0.22$ ($3.1$) & $0.86\pm0.19$ ($4.3$) & $0.00\pm0.20$ ($-0.4$) & $0.86\pm0.35$ ($2.7$) \\
17 & Hosts fainter than $T=10$ & 127/55/85 & $0.55\pm0.24$ ($2.3$) & $0.46\pm0.21$ ($1.9$) & $0.51\pm0.16$ ($3.5$) & $0.03\pm0.19$ ($-0.2$) & $0.47\pm0.28$ ($1.8$) \\
18 & Rotation period $<12$\,d & 60/25/28 & $0.75\pm0.41$ ($1.6$) & $1.27\pm0.49$ ($2.5$) & $0.88\pm0.30$ ($2.7$) & $-0.05\pm0.64$ ($-0.1$) & $0.93\pm0.73$ ($1.5$) \\
19 & Consistent sector periods & 43/17/16 & $0.87\pm0.34$ ($1.9$) & $1.19\pm0.58$ ($2.1$) & $0.96\pm0.35$ ($2.7$) & $0.10\pm1.14$ ($0.1$) & $0.86\pm0.88$ ($1.1$) \\
20 & Rotation periods $<5$\,d removed & 147/64/87 & $0.68\pm0.22$ ($3.0$) & $0.59\pm0.20$ ($2.9$) & $0.64\pm0.15$ ($4.4$) & $0.12\pm0.16$ ($0.3$) & $0.53\pm0.28$ ($2.0$) \\
21 & Known truncation, $\Delta=0.3$\,dex & 105/48/60 & $0.68\pm0.23$ ($2.7$) & $0.55\pm0.21$ ($2.5$) & $0.65\pm0.16$ ($3.9$) & $0.04\pm0.16$ ($-0.1$) & $0.62\pm0.32$ ($2.2$) \\
22 & \gaia\ DR4 epoch photometry$^{a}$ & 264/223/288 & $0.81\pm0.18$ ($4.2$) & $0.06\pm0.17$ ($0.2$) & $0.40\pm0.12$ ($3.0$) & $-0.03\pm0.11$ ($-0.2$) & $0.43\pm0.19$ ($2.3$) \\
\cutinhead{Host sample}
23 & Orbital inclination $>45^\circ$ & 125/45/66 & $0.85\pm0.49$ ($1.7$) & $1.88\pm0.61$ ($3.0$) & $1.08\pm0.39$ ($3.0$) & $-0.25\pm0.54$ ($-0.5$) & $1.34\pm0.77$ ($1.8$) \\
24 & $T_{\rm eff}$ below median & 67/28/55 & $0.70\pm0.43$ ($2.4$) & $0.63\pm0.31$ ($1.9$) & $0.73\pm0.27$ ($3.1$) & $0.12\pm0.20$ ($0.2$) & $0.61\pm0.41$ ($1.6$) \\
25 & $T_{\rm eff}$ above median & 81/36/34 & $0.57\pm0.23$ ($2.9$) & $0.56\pm0.24$ ($2.0$) & $0.57\pm0.16$ ($2.8$) & $-0.08\pm0.29$ ($-0.2$) & $0.65\pm0.45$ ($1.7$) \\
26 & $T$ below median & 87/31/32 & $0.66\pm0.27$ ($1.9$) & $0.39\pm0.34$ ($0.5$) & $0.54\pm0.19$ ($2.1$) & $-0.15\pm0.37$ ($-0.5$) & $0.69\pm0.50$ ($1.5$) \\
27 & $T$ above median & 61/33/57 & $0.61\pm0.52$ ($1.6$) & $1.02\pm0.21$ ($3.6$) & $0.79\pm0.24$ ($2.6$) & $0.14\pm0.22$ ($0.4$) & $0.65\pm0.37$ ($2.0$) \\
28 & Rotation period below median & 80/33/37 & $0.70\pm0.32$ ($1.9$) & $1.17\pm0.38$ ($2.8$) & $0.82\pm0.25$ ($3.0$) & $-0.20\pm0.51$ ($-0.5$) & $1.02\pm0.54$ ($2.1$) \\
29 & Rotation period above median & 68/31/52 & $0.61\pm0.33$ ($2.1$) & $0.22\pm0.21$ ($1.0$) & $0.44\pm0.18$ ($2.6$) & $0.28\pm0.15$ ($1.4$) & $0.16\pm0.33$ ($0.5$) \\
30 & {[M/H]} below median & 57/44/49 & $0.79\pm0.50$ ($1.9$) & $0.43\pm0.23$ ($1.7$) & $0.55\pm0.21$ ($2.9$) & $0.04\pm0.26$ ($0.1$) & $0.51\pm0.40$ ($1.4$) \\
31 & {[M/H]} above median & 91/20/40 & $0.68\pm0.25$ ($3.1$) & $1.02\pm0.36$ ($2.7$) & $0.77\pm0.21$ ($3.7$) & $0.06\pm0.27$ ($0.0$) & $0.71\pm0.45$ ($1.8$) \\
32 & $e<0.4$ & 60/24/38 & $0.67\pm0.30$ ($2.9$) & $0.69\pm0.45$ ($1.5$) & $0.74\pm0.26$ ($3.2$) & $-0.14\pm0.32$ ($-0.4$) & $0.88\pm0.51$ ($2.0$) \\
33 & $e\geq0.4$ & 88/40/51 & $0.77\pm0.31$ ($1.9$) & $0.49\pm0.21$ ($2.2$) & $0.61\pm0.18$ ($3.0$) & $0.18\pm0.21$ ($0.4$) & $0.43\pm0.35$ ($1.3$) \\
34 & Matched to SC hosts$^{b}$ & 73/34/89 & \nodata & \nodata & $0.54\pm0.24$ ($1.7$) & $0.06\pm0.17$ ($-0.2$) & $0.49\pm0.28$ ($1.8$) \\
\cutinhead{Field-star controls (expected slope zero)}
35 & Searched field stars, scale $2.5^\circ$ & 512/435/548 & $0.05\pm0.07$ & $-0.03\pm0.05$ & $0.01\pm0.04$ & $0.05\pm0.06$ & \nodata \\
36 & Searched field stars, scale $5^\circ$ & 512/435/548 & $-0.01\pm0.07$ & $-0.08\pm0.05$ & $-0.05\pm0.04$ & $0.05\pm0.05$ & \nodata \\
37 & Rotators matched as the reference & 148/64/89 & $-0.04\pm0.11$ & $0.05\pm0.06$ & $-0.01\pm0.06$ & $0.08\pm0.07$ & \nodata \\
38 & Reference-matched rotators within $5^\circ$ & 148/64/89 & $-0.17\pm0.11$ & $-0.08\pm0.10$ & $-0.13\pm0.07$ & $-0.12\pm0.09$ & \nodata \\
\enddata
\tablecomments{Slopes of the amplitude residual on $\log_{10}\sin i$, estimated using the Theil--Sen method unless otherwise specified, with the standard deviation of the stratified permutation null and, in parentheses, the permutation significance in units of $\sigma$. Because the permuted slopes need not be centered on zero, the uncertainties and significances need not agree. GP, BD, and SC denote giant planets, brown dwarfs, and stellar companions. $N$ lists host counts in GP/BD/SC order. A dash denotes the Case 1 sample. For the controls, $N$ counts hosts, not matched field stars. The contrast gives the slope difference between the hosts below $q=0.1$ and the stellar companions, the standard deviation of a null in which the group labels of the pooled hosts are permuted, and in parentheses the one-sided permutation probability expressed as an equivalent Gaussian significance in units of $\sigma$. Medians are those of all 301 hosts. Field-star controls assign the orbital inclination of each host to eight matched field stars and give bootstrap uncertainties. Cases 35 and 36 use searched hosts passing the control quality cuts.}
\tablenotetext{a}{Logarithmic rms of the $G$-band epoch photometry for the most active half of each population.}
\tablenotetext{b}{The two hosts below $q=0.1$ nearest to each stellar-companion host in $T_{\rm eff}$, $T$, and rotation period, matched with replacement, giving 107 distinct hosts.}
\end{deluxetable}

Across the analyses in Table~\ref{tab:bias}, the amplitude slope below $q=0.1$ is consistently positive, but the significance of its contrast with stellar companions varies substantially. We compare the adopted analysis (Case~1) with alternative methods (Cases~2--10), observational selections (Cases~11--22), and host subsamples (Cases~23--34), followed by field-star controls (Cases~35--38). Subsample boundaries use the medians of all 301 hosts or thresholds adopted elsewhere in this Letter. Given the sample overlap, these tests assess robustness rather than provide independent confirmations.

\subsection{Robustness of the Alignment Signal}
\label{app:periods}

Below $q=0.1$, the combined slope remains significant at $3.3\sigma$ or more when we adjust for stellar properties within the host sample, restrict the field-star reference to $5^\circ$ around each host, or change the permutation bins. Omitting any one host changes the adopted slope by less than 0.04, while restricting the sample to more precise inclinations steepens it (Cases~12 and~13). Sampling fluctuations could account for slopes exceeding the prediction for perfect alignment in small subsamples, including $1.88\pm0.61$ for the 45 brown-dwarf hosts with inclinations above $45^\circ$ and $1.06\pm0.42$ for giant-planet hosts with inclination uncertainties below $10^\circ$.
Least squares gives a lower combined slope of $0.31\pm0.12$ ($3.0\sigma$, Case~8). Its sensitivity to large residuals is most apparent among brown dwarfs, where a few nearly face-on systems pull the slope down to 0.19. Omitting the three most influential hosts as a diagnostic raises it to 0.50. In the full brown-dwarf sample, the rank correlation between amplitude residual and $\log_{10}\sin i$ is the strongest of the three groups ($\rho=+0.35$).

The field-star control slopes lie within 0.08 of zero in Cases~35--37 and range from $-0.17$ to $-0.08$ when we restrict matched rotators to $5^\circ$ around each host (Case~38). Applying the same restriction to the host reference changes the combined slope only from 0.66 to 0.64 (Cases~1 and~10).
To test how period errors affect the choice of reference stars, we double or halve each giant-planet host's TARS period with probability 0.3. The median recovered slope decreases by 0.04. Hosts with face-on orbits show more sector-to-sector disagreement in their periods (52\% of giant-planet hosts below $45^\circ$ and 36\% above it, $p=0.17$), but the hosts with periods below 12\,d or with consistent sector periods give steeper slopes (Cases~18 and~19). We cannot exclude a contribution from period errors that depend on the orbital inclination.

\subsection{Robustness of the Mass-ratio Dependence}
\label{app:bias}

The slope below $q=0.1$ exceeds the stellar-companion slope in every host analysis, but the significance of the difference ranges from $0.5\sigma$ to $2.7\sigma$. The stellar-companion slope ranges from $-0.25$ to 0.28. The contrast decreases from $0.60\pm0.28$ in Case~1 to $0.37\pm0.24$ with a quadratic adjustment (Case~5), $0.35\pm0.22$ with least squares (Case~8), and $0.25\pm0.31$ without the field-star reference (Case~7). In the last case, faster rotation among stellar-companion hosts with nearly edge-on orbits may contribute to their positive raw slope.
Brown dwarfs and stellar companions differ in slope by $0.53\pm0.28$ despite similar median separations (2.0 and 1.8\,au), median eccentricities (0.45 and 0.47), and inclination distributions (Figure~\ref{fig:sample}). Both groups have inclination uncertainties of order $1^\circ$. The median uncertainty is smallest for stellar companions ($0.8^\circ$, compared with $6.5^\circ$ for giant planets), making measurement error an unlikely explanation for their low slope.

TARS flags 97\% of stellar-companion hosts as possible binaries, compared with 16\% of giant-planet hosts. The flag coincides with a \gaia\ DR3 RUWE above 1.4 or a DR3 non-single-star solution, either of which could reflect the orbital motion measured in DR4. At fixed color, stellar-companion and brown-dwarf hosts have the same median offset in absolute $G$ magnitude ($+0.08$\,mag). No stellar-companion host lies more than 0.3\,mag above the relation, whereas an unresolved equal-mass companion would brighten the system by 0.75\,mag.
The companions contribute a median of 0.1\% of the \tess\ flux, and the stellar-companion slope is flat in both halves of this fraction ($0.09\pm0.21$ and $0.10\pm0.28$). Excluding periods shorter than 5\,d, which might originate in an active companion, gives a contrast of $0.53\pm0.28$ (Case~20).

To account for the cooler, fainter stellar-companion hosts, we match them to 107 hosts below $q=0.1$ in effective temperature, \tess\ magnitude, and rotation period. The contrast remains $0.49\pm0.28$ (Case~34), and the cooler half of the full sample below $q=0.1$ has the steeper slope ($0.73\pm0.27$ versus $0.57\pm0.16$). The \gaia\ epoch photometry gives a contrast of $0.43\pm0.19$ for hosts drawn from the same gold sample (Case~22).
The period cuts in Cases~18 and~19 leave only 28 and 16 stellar companions, respectively. For periods longer than the sample median of 14.6\,d (Case~29), the slopes are $0.44\pm0.18$ below $q=0.1$ and $0.28\pm0.15$ for stellar companions, whereas for shorter periods (Case~28) they are $0.82\pm0.25$ and $-0.20\pm0.51$. As rotation periods approach the length of a \tess\ sector, measured amplitudes may become less sensitive to inclination. The present data cannot distinguish this effect from an intrinsic dependence of alignment on rotation period.

\subsection{Sensitivity of the Inferred Obliquity Dispersions}
\label{app:dispersion}

\begin{figure}
\centering
\includegraphics[width=\textwidth]{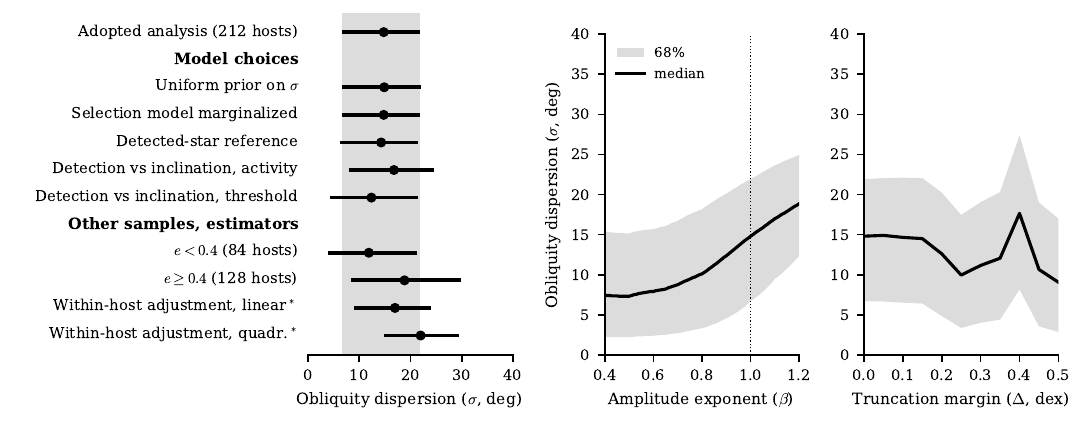}
\caption{Obliquity dispersion of the giant planets and brown dwarfs under alternative model choices. The left panel shows the median and 68\% credible interval for $\beta=1$, and the grey band marks the 68\% interval of the adopted analysis. Model choices change only the forward model and keep the observed slope. Rows marked with asterisks map the slopes of the within-host adjustments of Table~\ref{tab:bias} through the same simulated likelihood, which is not calibrated for these estimators. The row on the detection model lets the detection of rotation depend on the orbital inclination. The middle and right panels show the same against the amplitude exponent $\beta$ and against the margin $\Delta$ of a truncation above the detection threshold, evaluated every 0.01 in $\beta$ and every 0.05\,dex in $\Delta$. \label{fig:dispersion}}
\end{figure}

For giant planets and brown dwarfs combined, the 95\% upper limit on the dispersion ranges from $22^\circ$ to $29^\circ$ as we vary $\beta$ between 0.4 and 1.2 (Figure~\ref{fig:dispersion}). A uniform prior on $\beta$ from 0.3 to 1.2 yields $12^\circ\pm8^\circ$ with an upper limit of $26^\circ$. A uniform prior on $\sigma$, drawing the selection parameters from their posterior distributions instead of fixing them at the posterior medians, or building the simulated reference from detected field stars changes the upper limit by at most $1^\circ$.
To reduce sensitivity to the detection model, we require both observed and simulated logarithmic amplitudes to exceed the detection threshold by a margin $\Delta$. For $\Delta=0.1$--0.5\,dex, the observed slopes range from 0.49 to 0.74, compared with 0.76--0.84 for perfect alignment. The 95\% upper limit ranges from $22^\circ$ to $27^\circ$ for margins up to 0.3\,dex, rises to $38^\circ$ at 0.4\,dex, and returns to $23^\circ$ at 0.5\,dex.

The adopted selection model underpredicts the dependence of rotation detection on orbital inclination. To assess the impact of this discrepancy on the inferred obliquities, we introduce an additional inclination dependence into the stellar activity model by adding $\gamma(\sin i-0.75)$ to the logit of the activity probability, where $\gamma$ controls the strength of this dependence. The other selection parameters keep their fitted values, and $\gamma$ is chosen so that simulated aligned samples approximate the observed differences between the detected fractions above and below $60^\circ$, which are 0.12 for giant-planet hosts and 0.03 for brown-dwarf hosts. This gives $\gamma=2.4$ for giant-planet hosts and $\gamma=0.6$ for brown-dwarf hosts. For giant planets and brown dwarfs combined and $\beta=1$, the dispersion then becomes $17^{+8}_{-9}\,^\circ$, with a 95\% upper limit of $30^\circ$.

\section{Permutation Tests and Field-Star Controls}
\label{app:permutation}

We define the astrometric orbit significance as the ratio of the astrometric semimajor axis to its uncertainty. For the permutation tests, we divide the hosts into up to 12 quantile bins of orbit significance, with at least 10 hosts per bin. This gives 12 bins for the giant planets, six for the brown dwarfs, and eight for the stellar companions. For $B$ permutations, the one-sided $p$-value is $(k+1)/(B+1)$, where $k$ is the number of permutations yielding a slope at least as large as the observed value. All permutation tests, including the detection test of Section~\ref{sec:robustness} and the comparison of group slopes in Section~\ref{sec:stellar}, use $10^6$ permutations. The $4.4\sigma$ significance of the combined substellar sample rests on four permutations with larger slopes, so significances above about $4\sigma$ carry a Monte Carlo uncertainty of a few tenths of $\sigma$. For the comparison of group slopes, we shuffle the group labels of the pooled hosts, keeping each host's inclination and amplitude residual together and the group sizes fixed, without recomputing the residuals. The stratified version shuffles the labels within the 27 cells formed by the tertiles of effective temperature, \tess\ magnitude, and logarithmic rotation period.

The reference stars of Section~\ref{sec:amplitude} are the 64 nearest neighbors in effective temperature, logarithmic rotation period, and \tess\ magnitude, each divided by its matching scale of 100\,K, 0.05\,dex, and 0.3\,mag, respectively. A field star can serve as a reference for more than one host. For the control experiments in Cases~35 and~36, we assign each host's inclination to eight field stars matched in sky position, effective temperature, \tess\ magnitude, and distance, with angular scales of $2.5^\circ$ and $5^\circ$, respectively. Only matches with finite amplitude residuals and periods of at least 1\,d enter the slope calculation. For the control in Section~\ref{sec:significance}, we require detected rotation in both samples and add rotation period to the matching variables. Cases~37 and~38 use the eight nearest field rotators in the same three coordinates as the amplitude reference, without a sky restriction in Case~37 and within $5^\circ$ of the host in Case~38. For each control, we estimate the uncertainty from the standard deviation of 500 bootstrap slopes, resampling hosts together with their matched stars.

\section{Simulated Amplitude Slopes}
\label{app:simulation}
\setcounter{figure}{0}

For an active host, we model the latent logarithmic modulation amplitude as
\begin{equation}
 y^*=\boldsymbol{g}\cdot\boldsymbol{z}
 +c_P\log_{10}P_{\rm rot}
 +\beta\log_{10}\sin i_\star+s\,\epsilon,
\end{equation}
where $\boldsymbol{z}$ contains an intercept, the \tess\ magnitude, and the effective temperature, with corresponding coefficients $\boldsymbol{g}$. The coefficients $c_P$ and $\beta$ describe the dependence of the amplitude on rotation period and stellar inclination, respectively, while $s$ is the intrinsic scatter and $\epsilon$ is drawn from a standard normal distribution.
We model the probability of activity as a logistic function of standardized tangential velocity. For active hosts, detection requires $y^*$ to exceed the 2.5th percentile of logarithmic amplitudes among TARS field rotators at 3800--5800\,K, measured in 0.5-mag bins and interpolated in \tess\ magnitude.
We use measured TARS periods for detected hosts. For undetected and simulated hosts, we draw periods from the 200 nearest TARS field rotators in effective temperature and magnitude. To correct for the overrepresentation of easily detected periods, we weight each period by the inverse detection probability averaged over isotropic spin orientations.

For each companion group and adopted value of $\beta$, we fit this model to the rotational modulation detections, amplitudes, and periods, accounting for non-detections and adopting the obliquity prior of \citet{Fabrycky2009}. We sample the posterior with the No-U-Turn sampler \citep{Hoffman2011Nuts} in NumPyro \citep{numpyro2025}, with uniform priors on the selection parameters, and evaluate the integrals over the unknown inclinations, obliquities, and rotation periods with 80 fixed random draws per host. Although we fit the dispersion jointly with the selection parameters, we use this fit to set $\boldsymbol{g}$, $c_P$, $s$, and the activity parameters to their posterior medians for the simulations. For the giant-planet hosts, the logarithmic amplitude decreases by $0.91\pm0.12$\,dex per dex in rotation period, with a latent scatter of $s=0.20$\,dex. We calculate the simulated amplitude residuals by subtracting the stellar-property and rotation-period terms from the logarithmic amplitudes, approximating the matched field-star reference used in our observational analysis.

We generate 5000 realizations at each obliquity dispersion, sampled from $0^\circ$ to $40^\circ$ in steps of $2^\circ$ and at coarser intervals up to $180^\circ$, as well as for isotropically oriented spins. To infer the reported dispersions, we evaluate the kernel density of the simulated slopes at the observed slope for each trial dispersion. Posteriors are evaluated and normalized over $0.05^\circ\leq\sigma\leq180^\circ$, which also defines the bounds of the uniform prior on $\sigma$ adopted in Appendix~\ref{app:dispersion}. Isotropic spins ($\kappa=0$) are simulated separately.

We assess the calibration of the inferred obliquity dispersions by constructing the likelihood from half of the simulations at each dispersion and using 1000 of the remaining realizations as mock observations. We perform this test for the giant-planet, brown-dwarf, and combined substellar samples. Across input dispersions of $10^\circ$--$40^\circ$, the coverage of the 68\% credible intervals ranges from 57\% to 88\%, falling to 57\%--68\% at $26^\circ$--$30^\circ$, while that of the 95\% upper limits remains at least 94\%. For perfectly aligned populations, the posterior medians range from approximately $8^\circ$ to $13^\circ$, indicating that our analysis cannot distinguish dispersions below about $10^\circ$ from perfect alignment. The selection parameters are not refitted for each mock sample, so these tests assess coverage conditional on the fitted selection model.

\section{Gaia DR4 Epoch Photometry}
\label{app:gaia}

We use \gaia\ DR4 epoch photometry to test whether the inclination dependence seen with \tess\ persists without requiring a measured rotation period. We consider the 1564 hosts in the gold sample after excluding the 236 in resolved wide binaries identified by \citet{ElBadry2021}. For each host, we normalize the $G$-band fluxes of individual field-of-view transits by their median, reject outliers beyond five scaled median absolute deviations, and compute the rms of the remaining fluxes for hosts with at least 20 accepted transits. The hosts have a median of 84 measurements spanning 5.3\,yr. Among hosts searched by TARS, at fixed $G$, those with detected rotation periods have rms amplitudes larger by 0.41\,dex than those without, and their rms amplitudes correlate with the TARS amplitudes (Spearman $\rho=0.53$).

To identify hosts with measurable rotational variability, we remove the linear temperature dependence of the chromospheric activity index derived from the Ca\,{\sc ii} infrared triplet in Radial Velocity Spectrometer data \citep{Lanzafame2023}. The residual index correlates with photometric rms ($\rho=0.65$) but only weakly with orbital inclination ($|\rho|\leq0.11$). We retain the more active half of each population, comprising 264 giant-planet, 223 brown-dwarf, and 288 stellar-companion hosts.
We regress the logarithmic rms on the effective temperature from the \gaia\ spectra, $G$, and $G_{\rm BP}-G_{\rm RP}$, and measure the Theil--Sen slope of the residuals against $\log_{10}\sin i$, applying the permutation test described in Section~\ref{sec:significance}. For brown dwarfs, we fit the regression to the full activity-selected sample before splitting it at the boundary used in Figure~\ref{fig:massratio} ($q\simeq0.071$).

The slope is $0.81\pm0.18$ ($4.2\sigma$) for giant planets, $0.06\pm0.17$ for brown dwarfs, and $-0.03\pm0.11$ for stellar companions. This difference persists when we retain the most active 20\%--60\% of each population, although including all giant-planet hosts reduces their slope to $0.29\pm0.14$.
Among brown-dwarf hosts, the residual activity index correlates weakly with orbital inclination ($\rho\approx0.1$). Removing the activity cut changes the lower-$q$ slope from $0.49\pm0.27$ ($1.6\sigma$) to $0.25\pm0.14$ and the higher-$q$ slope from $-0.26\pm0.19$ to $-0.03\pm0.10$. The \gaia\ photometry thus supports the contrast between giant planets and stellar companions, although the brown-dwarf results are sensitive to activity selection. Without accounting for rotation period, this analysis provides a complementary test of spin--orbit alignment rather than a quantitative constraint on stellar obliquities.

\end{CJK*}

\bibliography{main}
\bibliographystyle{aasjournalv7.1}

\end{document}